# Small Telescopes, Big Surveys: The Continuing Value of Amateur Variable Star Photometry

**Jeremy Shears**

## Abstract

Synoptic sky surveys have transformed variable star astronomy, providing unprecedented photometric coverage of millions of objects. Rather than diminishing the role of amateur observers, however, they create new opportunities. Surveys have limitations in magnitude range, cadence, sky coverage and operational lifetime, leaving important observations to be made by amateurs. Continuous monitoring, long-term observations, rapid follow-up and targeted observations remain particularly valuable for pulsating stars, eclipsing binaries, cataclysmic variables & eruptive stars, and rare transients. Modern digital cameras and smart telescopes have further enhanced these capabilities, whilst visual observations remain important for bright objects and unpredictable events.

## Introduction: the variable star observer in the synoptic survey era

It is often said that astronomy is one of the few remaining sciences where amateurs can still contribute to research, and the study of variable stars is one of the fields regularly cited to exemplify that this is the case. Members of the BAA Variable Star Section (VSS), often equipped with only modest equipment, have contributed important observations that have helped push back the frontiers of variable star science for more than 130 years. The VSS observations database in fact extends back to 1840, some fifty years before the Association was founded.

At the time of writing, the VSS database has accumulated over 5.4 million observations (Figure 1) (1). They include visual observations, photographic measurements, and, increasingly, digital photometry. These records have provided the basis for published analyses and have contributed directly to professional research. VSS observers continue to go out night after night to add to the tally of observations.

However, professional astronomy is now firmly in the era of large time-domain surveys. Modern automated facilities can monitor millions of stars, identifying changes in brightness that would have been impossible to discover systematically only a few decades ago. Facilities such as the Zwicky Transient Facility (ZTF) (2), Pan-STARRS (3), the Transiting Exoplanet Survey Satellite (TESS) (4) and the Vera C. Rubin Observatory's Legacy Survey of Space and Time (LSST) (5) are creating photometric datasets on a scale that earlier generations of astronomers could scarcely have imagined. Future surveys will increase both the quantity and quality of available data. Table 1 shows the main characteristics of some of the recent, current and planned sky surveys.

Figure 2 shows the number of known variable stars from the mid nineteenth century until today (note, this is a logarithmic plot). The rapid growth since 2010 is mainly due to surveys. At the time of writing, the AAVSO Variable Star Index catalogues over 10.2 million stars (6).

The advent of these synoptic sky surveys might appear to reduce the need for traditional variable star observing. If a survey telescope can measure millions of stars with greater precision than an amateur observer, what remains for the individual observer with a small telescope?

In the author's 2017 BAA Presidential Address on cataclysmic variable (CV) stars, the role of amateur observations of CVs in the era of synoptic surveys was considered (7). At the time, the advent of Gaia photometry (8) and the announced plans for ground-based synoptic surveys such as LSST appeared likely to have major implications for amateur CV work. However, it was concluded that the discovery of new CVs would open opportunities for amateurs to help characterise them, heralding a ‘new golden age of cataclysmic variable star astronomy’. (7)

In the decade since those remarks were written, further synoptic surveys have come along. What, then, of future surveys and their implications for amateur variable star work more broadly, rather than for CVs alone? Do they sound the death knell of amateur variable star observations? Or is it a case, to seriously misquote Oscar Wilde, of the reports of the death of amateur variable star observing being greatly exaggerated?

This paper considers the characteristics of recent, current and planned sky surveys and examines how they fit with variable star work conducted by amateurs. Its focus is variable star photometry; although spectroscopy is largely beyond its scope, it is nevertheless an increasingly fruitful research area for amateurs. The paper then considers the opportunities that large surveys provide for amateur observers as well as considering the areas of variable star astronomy in which the amateur contribution remains important, including visual observations.

## Sky surveys: characteristics and limitations

Even the most ambitious sky survey programmes have defined lifetimes, observing strategies and technical limitations (Table 1).

The very characteristics that make synoptic surveys successful also impose limitations. Each survey has its specific scientific objectives, such as the detection of exoplanet transits or transient events, rather than monitoring variable stars *per se*. Variable star observations are often a by-product of the principal scientific objectives of the survey.

Figure 3 explores the magnitude range covered by a range of recent and future surveys. Amateur observers can potentially cover a very wide range, approximately magnitude −5 to +20, using a combination of visual and digital techniques, although an individual observer may cover only part of this range. By contrast, surveys tend to concentrate on fainter objects, typically over a range extending from around magnitude 13 to 25. Their detectors can become saturated when observing brighter stars, limiting their usefulness for some of the brightest variables.

Let us consider some examples.

ZTF has a photometric range of approximately magnitude 13–21 (2), while LSST will extend to approximately magnitude 24.5 in the g band. (5) Most future surveys will concentrate on relatively faint objects, although there are notable exceptions. ESA's PLAnetary Transits and Oscillations of stars (PLATO) (9), scheduled for launch in 2027, will observe a predominantly bright-star sample. NASA's planned Habitable Worlds Observatory (10) is also intended to observe bright stars, although its launch is not currently expected until the mid-2040s.

Figure 4 shows the magnitude ranges of stars that constitute the three main VSS observing programmes: Pulsating Stars (11), Eclipsing Binaries (12), and Cataclysmic & Eruptive Variable Stars (13). Comparing these ranges with those of the surveys presented in Figure 3, all drawn to the same photometric scale, demonstrates that a significant proportion of VSS targets are too bright for many survey facilities. Such a comparison does not tell the whole story, however, since amateurs observe many stars that are not included in the VSS programmes.

Another important characteristic of surveys is their observing cadence: how frequently a particular field is revisited. The cadence of a wide-field survey is determined by the need to cover the entire sky, or a large fraction of it, efficiently. An individual object may therefore be observed at intervals that are too long to resolve rapid changes occurring on timescales of minutes or hours. Cadence is determined by the observing strategy of each survey, which in turn reflects its scientific objectives.

Let us again use ZTF as an example. Its wide field of view and rapid survey capability make it extremely effective at detecting changes across large areas of sky. It has discovered large numbers of transients and variable stars, providing alerts that can trigger detailed follow-up observations. The ZTF Northern Sky Survey has a nominal three-day cadence, while the Galactic Plane Survey has a cadence of approximately one day (2).

By contrast, LSST presents a more complex picture because it has several observing programmes, of which the Wide-Fast-Deep (WFD) survey is the core component. Approximately 80% of the observing time is allocated to WFD. (5) Its cadence is designed to balance the depth required for cosmology with a temporal candence required to study transient phenomena and moving objects. Under the baseline strategy, a particular field will generally be imaged every few days over the ten-year survey. To identify moving Solar System objects such as asteroids, the telescope also obtains visits in pairs during a single night, generally separated by approximately 33 minutes.

Pan-STARRS demonstrates a similar principle. Its Medium-Deep Survey observes selected fields at a cadence of approximately three days in multiple passbands (3).

A cadence of approximately one to a few days presents a limitation for targets such as nova eruptions, dwarf-nova outbursts, eclipsing binaries and active galactic nuclei whose brightness can change rapidly. A survey observation may reveal that a star has brightened or faded, but it may not show the detailed evolution of the event. The shape of an eclipse, the development of superhumps in a cataclysmic variable, or rapid fluctuations in a blazar may require continuous time-series photometry. A small telescope observing one target for several hours can therefore provide information that a survey designed to monitor millions of objects may not capture.

TESS provides a useful comparison because it is capable of high-cadence photometry. In its observing fields, TESS can obtain exceptionally valuable light curves with high photometric precision and time resolution, particularly for bright stars. TESS data were used to study stunted outbursts on the novalike variable V1116 Cep, which is usually around magnitude 14 (14). However, its observing strategy is determined by the requirements of the mission. Individual regions of sky are generally monitored for approximately 27 days before the satellite moves to another sector, although the exact coverage varies with location and mission phase. This creates gaps, often many months long, that are problematic when studying variables with periods longer than the TESS observing window, with irregular behaviour or rare transient events. (14)

Future survey concepts seek to increase observing cadence still further. The Argus Optical Array, for example, is intended to survey a substantial fraction of the sky at high cadence from 2027 and to greatly improve transient detection (15). However, increasing the rate at which new events are detected will also create a greater demand for targeted follow-up observations.

The area of sky covered by an Earth-based survey is determined, amongst other things, by its geographical location. LSST, located in Chile, will have access to the southern and equatorial sky but cannot observe the far northern sky. ZTF, based at Palomar Observatory in California, has access to much of the northern sky and extends into the southern sky to approximately declination $-30°$. Space-based surveys can, in principle, obtain much more extensive sky coverage, although individual missions are still subject to their own observing strategies and constraints. Thus, NASA's Nancy Grace Roman Space Telescope, launched in August 2026, combines an enormous static survey area with two quite different time-domain regimes — a few square degrees monitored every ~12 minutes, and tens of square degrees revisited every ~5 days (16).

Finally, there is the question of how long any particular survey will operate (not to mention that survey commencement dates are often over optimistic). Synoptic surveys are funded for finite periods. ZTF and TESS both began operating in 2018 and have subsequently received extensions. LSST is planned to operate for ten years. The continuity of any particular survey cannot therefore be assumed indefinitely. Space missions are also subject to operational constraints, including the degradation or exhaustion of spacecraft systems and instruments.

These limitations define the areas in which complementary observations by amateurs can be particularly valuable.

## Opportunities arising from sky surveys

As the surveys find increasing numbers of variable objects, deciding which ones warrant detailed follow-up has itself become a challenge. The amateur observer has a unique opportunity here because they can select individual objects for intensive monitoring where such observations are likely to produce the greatest scientific return.

This is not a new concept. When the author began observing variable stars more than two decades ago, much of his work, like that of many other amateurs, involved following up newly discovered CVs from the Sloan Digital Sky Survey (SDSS) (7). These objects had been identified spectroscopically and, in some cases, photometrically. The next step was to characterise and classify the new discoveries. Amateur astronomers, often working in collaboration with professionals, played an important role in the process and continue to do so. Similar work has followed discoveries and alerts from Gaia, ZTF and other surveys.

Similar opportunities will arise from future surveys, although many discoveries will be too faint for most amateur equipment. Thus, once LSST identifies an unusual object, intensive follow-up may be required. Complete eclipses, continuous outburst coverage, rapid-cadence observations or long-term monitoring beyond the survey lifetime are all areas where amateur observers can make important contributions.

A key difference is that there will be many more newly discovered objects to investigate. Thus, collaboration between observers will become increasingly important. As mentioned earlier, although spectroscopy is beyond the scope of the present paper, it is nevertheless an increasingly fruitful research area for amateurs and several VSS observers are actively engaged with it.

The amateur variable star observer of the future will therefore increasingly select scientifically interesting objects from survey alerts. An amateur telescope should not be thought of simply as a smaller version of a survey telescope. Its main advantage is flexibility. An observer can choose an individual object, decide when and how often to observe it, and continue monitoring it after a particular survey has moved on. Once an amateur astronomer has decided on a project they can proceed with it the next clear night - no need for a telescope time allocation committee to be consulted!

Although outside the scope of this paper, it should be acknowledged that the vast amount of survey photometry that is readily available, provides the amateur astronomer another opportunity: data mining. Here anyone, without any means of making observations themselves perhaps due to lack of equipment or access to dark skies, can still make a valuable contribution to variable star astronomy. Examples of data mining research projects on specific stars are regularly published in the VSS *Circulars*. (17)

## Continuing the historical record: from visual estimates to digital observing

Having considered how the new age of synoptic surveys will provide opportunities for amateur observers, it is useful to step back for a moment and consider how the practice of variable star astronomy has evolved.

For well over a century the vast majority of observations were visual. Photographic observations took off in the 1960s, with photoelectric photometry emerging in the 1970s, then digital observations with CCDs from 1994. Each technology added new possibilities rather than simply replacing what came before. Each new observing technique has expanded the range of scientific questions that amateurs can address while preserving the value of earlier observations.

The arrival of digital imaging has sometimes encouraged the idea that visual variable star observing belongs mainly to the past. Yet, visual observing remains important and particularly valuable for bright variables — in the case of Betelgeuse, the naked eye is one of the most useful detectors available (18) (19)— and for transient events.

A visual observation can be made quickly and requires relatively little equipment. Sometimes an observation can be secured during a brief gap in the clouds. It is independent of computer hardware, software compatibility and electronic reliability. Most importantly, an experienced observer who knows a star's normal behaviour may recognise an unexpected change immediately.

A visual observer is not merely estimating a brightness value. As part of their ongoing observing, they gain familiarity with an astronomical object over many years. The observer may notice that a star ‘looks odd’ even before a detailed analysis of the observation has been undertaken.

Visual observations also provide continuity with historical datasets extending back many decades. Such continuity is particularly important for variables whose behaviour changes over timescales much longer than those of individual observing programmes.

Nevertheless, the arrival of CCD cameras transformed amateur photometry. With relatively modest financial investment, observers could obtain improved photometric precision and reach fainter objects. Time-series CCD photometry opened new opportunities, particularly for eclipsing binaries, cataclysmic variables and rapidly varying objects where the shape of a light curve contains important astrophysical information.

Modern CMOS cameras continue the trend. Their use in smart telescopes is also opening new avenues while bringing new observers into variable star astronomy. An amateur equipped with modern digital imaging equipment can now obtain thousands of measurements during a single observing session, allowing detailed studies of phenomena that change on timescales of minutes or hours.

Continuity of observation is particularly important because many variable stars operate on timescales far longer than those of individual observing programmes. A pulsating red giant, a symbiotic star or an R Coronae Borealis variable may reveal important changes only when observations spanning many decades are examined together. In such cases, the observer's commitment to maintaining a long-term record can be as important as the precision of any individual measurement.

Amateur observations should be preserved, archived and accompanied by reliable information about how they were obtained – and continually added to. An important attribute of the VSS database is that reduced observations can be recalculated if improvements are made to the comparison star sequence from which the magnitude was derived.

## Pulsating stars: the scientific potential of a long-term light curve

Pulsating stars, particularly Mira-type long-period variables (LPVs) and semiregular variables, illustrate especially well why amateur observations remain useful alongside the large sky surveys. Moreover, the large magnitude ranges of many LPVs are problematic for many surveys, perhaps capturing the faint end but saturated at the bright end. There are 240 stars on the VSS Pulsating Stars programme. (11)

These cool, giant stars can have periods of several hundred days, while their amplitudes and light curve profiles may change from cycle to cycle. Consequently, understanding their behaviour requires observations extending over many cycles and, ideally, over many decades. The BAA Variable Star Section has contributed to the record since its formation in 1890. The VSS database also contains observations extending back to the mid nineteenth century, providing an historical baseline that no modern survey can recreate.

A long sequence of visual estimates can reveal changes in period and amplitude, the relative steepness of the rising and declining branches of the light curve, and changes in the overall shape of successive cycles. For Mira variables, such changes may provide information about pulsation changes and evolution of these stars on the asymptotic giant branch of the HR diagram. For semiregular variables, where the light curve may contain more than one period and may change in amplitude or phase, observations accumulated over many decades are particularly valuable. Bright Mira stars and other pulsating stars are also being studied by amateurs using multicolour photometry with a range of filters (20) and spectroscopically (21) (22) – the latter represents an important technique in the amateur’s arsenal.

One of the best known LPVs, $\chi$ Cygni, provides an example (Figure 5). The VSS database contains more than 25,000 observations of the star, predominantly visual estimates, by approximately 240 observers, with the first made on 2 May 1842 by Joseph Baxendell. The recorded range extends from approximately magnitude 3.2 to 14.6 (1) but its amplitude varies substantially, sometimes reaching only magnitude 6.3 at maximum. Also, χ Cyg's pulsation period has increased by about 4 days since its discovery three centuries ago; today it is around 408 days (23).

T Ursae Minoris provides an unusually striking demonstration of what can be learned from a century-long record of amateur observations. For much of the twentieth century it behaved as a typical Mira variable, with a pulsation period of approximately 300 days and a visual amplitude of about five magnitudes. Its behaviour began to change during the 1970s, with a rapidly declining pulsation period, decreasing amplitude, a decline in mean luminosity and the appearance of a shorter secondary period. Changes in the pulsation period of T UMi have been investigated as possible evidence of stellar evolution. Mira variables are highly evolved giant stars on the asymptotic giant branch, and changes in their pulsation periods may provide clues to changes occurring within the star. It is thought that T UMi experienced a thermal pulse - a sudden flash of helium burning in a shell surrounding its core (24). This internal nuclear disruption physically altered the star's structure, causing it to shrink and change its entire pulsation pattern. T UMi no longer meets the technical definition of a Mira variable and is more accurately classified as a semiregular variable. (25)

W Cygni provides another instructive example. It has been on the VSS programme since 1891, and an analysis by J. J. Howarth examined almost a century of BAA observations. The data revealed two significant periods of approximately 131 and 234 days, whose amplitudes and relative importance changed with time. (26)

The importance of historical continuity becomes particularly apparent when the observations are compared with modern survey data. A survey can obtain photometry of enormous numbers of variables with excellent precision and homogeneous instrumentation. It cannot, however, measure the brightness of a star in 1950, 1900 let alone 1840. Once a long-term change has been identified in modern data, older amateur observations may become essential for determining whether that change is genuinely new, whether it has occurred before, and whether it forms part of a longer-term pattern.

The amateur observer who continues to monitor a Mira or semiregular variable is therefore not merely duplicating measurements made by automated surveys. They are extending an historical sequence of observations begun by previous generations of observers and which often spans several human lifetimes. Moreover, they are using a detector, the human eye, that has remained constant (within the range of normal physiological variation) over this time.

## Eclipsing binaries: calibrating the clock

Eclipsing binaries (EBs) represent another of the areas of variable star astronomy in which amateur observations can make a particularly valuable contribution. The reason is that an eclipse is not just a change in brightness; it is a precisely timed astronomical event.

Studying how EBs behave can give important insights into their stellar components. For example, binary star systems are very important in astrophysics because calculations of their orbits allow the masses of their component stars to be measured, which in turn allows other stellar parameters, such as radius and density, to be estimated. In fact, the only reliable way to gain precise measurements of stellar mass is through the study of EBs, except for a few rare cases where interferometry is possible.

Observing eclipsing binaries also gives insights into how one star affects the other: if they are sufficiently close and massive, their tidal forces will distort each other’s shape, information about which can be obtained from the light curve.

When observations are repeated over many years, changes in the orbital period can be detected as the binary system evolved. This can reveal processes such as mass transfer between the components, magnetic activity or the influence of additional companions, possibly even planets.

This makes EBs especially well-suited to long-term amateur monitoring. A professional observation may give a very accurate measurement of a few eclipses. By contrast, a network of amateur observers can instead accumulate dozens or hundreds of timings over many years. For many systems, that long sequence is more useful than any single measurement because it reveals whether the orbital period is changing. And, of course, the final analysis is agnostic as to whether the times on minimum eclipse were obtained by an amateur astronomer or by a sky survey.

The BAAVSS has a long tradition of contributing to the EB field. Historically, many eclipse timings were obtained visually, with observers estimating the brightness of a star throughout the event. The development of digital detectors has greatly expanded these capabilities, allowing amateurs to obtain detailed light curves with much higher precision. In recent years, amateurs have also used digital single-lens reflex cameras to measure times of minimum, while smart telescopes are providing another accessible route to time-series photometry (Figure 6). (27)

A good example of amateur contributions to eclipsing-binary ephemerides is provided by RZ Cassiopeiae. This bright Algol-type binary is particularly suitable for amateur observers because its eclipses are deep and last for several hours. In 2005–2006, Des Loughney, together with Janet Simpson and Melvyn Taylor, obtained timings of 19 eclipses over a six-month interval (28). Comparison of these measurements with previous eclipse timings showed that the adopted orbital period required refinement.

β Lyrae provides a further example of how long-term amateur observations can contribute to the investigation of changes in the orbital period of even a well-studied system. (29)

Recently, BAA observers have also used measurements of eclipse timings of post-common envelope binaries to probe for the presence of circumbinary bodies. (30)

## The continuing importance of amateur observations of cataclysmic and eruptive variables

CVs are another area in which amateur observers have made particularly valuable contributions. These are compact binary systems with a primary white dwarf and an evolved secondary companion star (usually a red dwarf). Large surveys continue to discover new CVs, and the arrival of increasingly powerful surveys should create further opportunities for amateur observers to provide intensive follow-up.

Dwarf novae, for example, can undergo outbursts separated by weeks, months or years. The principal amateur advantages are persistence and rapid response. An amateur observer can monitor a CV night after night and can respond immediately when an alert indicates that an outburst has begun.

The geographical distribution of amateur observers provides an additional advantage. Observers at different longitudes can effectively form a distributed observing network, extending coverage through the night and producing much more complete light curves than a single observing site could achieve. Such collaborations also mean that gaps due to poor weather at a particular site are less relevant. Such coordinated observing campaigns have become an important part of amateur astronomy. New technology has expanded rather than reduced the range of observations that can be made with relatively modest equipment. They have shed light on the evolution of the accretion discs during an outburst, as well as studying the size and masses of the white dwarf primary as well as the secondary star.

High-cadence, precise, multicolour photometry of even well-known dwarf novae, such as SS Cyg (Figure 7) (31) and CG Dra (32), during multiple outburst cycles remains a fruitful area for amateurs.

There is also useful work to be done on measuring the white-dwarf spin periods in highly magnetic CVs known as polars, or AM Her systems, to determine whether the white dwarf is spinning up or spinning down as the system evolves. This is an area that the Center for Backyard Astrophysics specialises in. (33) The phenomenon of *flickering*, apparently stochastic variations in the brightness of a CV associated with mass transfer, is also open to investigation. Though even here the visual observer has a role to play; Gary Poyner has monitored flickering in several dwarf novae including V391 Cam (34).

Increasing numbers of known CVs means that statistical analysis can be performed on larger samples of different classes of CVs. For example, a couple of decades ago there were relatively few WZ Sagittae-type CVs known (35). Today there are over 350 allowing more refined population analyses to be undertaken. Surveys are also bringing to light more examples of the comparatively rare class of helium dwarf novae, known as AM CVn systems (36).

Symbiotic systems are interacting binaries, usually composed of a cool giant and a hot white dwarf. They are characterised by significant brightness changes on various time scales from minutes to decades. Symbiotics are frequent prey of amateur observers, both visual and digital. In the latter case, multicolour photometry is particularly valuable (37) (38). One of the most famous symbiotic variables is T CrB. This is a symbiotic recurrent nova that exhibits quiescent and active phases between its classical nova eruptions, which have been detected by amateur astronomers. (39)

## Unusual events and the importance of rapid response: novae and R CrB stars

Some variable star phenomena are valuable precisely because they are rare. In such cases, the scientific opportunity may exist only for a short period, and rapid response can be more important than photometric precision alone.

Novae provide a particularly good example because they evolve on timescales well suited to coordinated amateur observations. A nova eruption may change significantly over hours or days. Although surveys now discover the majority of novae, amateurs can still play a role, particularly in areas that may be difficult for automated surveys to monitor, such as regions of sky close to the Sun or during twilight. Detailed photometric coverage throughout an eruption can provide important information about the physical processes occurring in the expanding ejecta. Amateur spectroscopists also contribute by characterising novae and monitoring their evolution – for example, Robin Leadbeater has confirmed novae spectroscopically, and measured their expansion velocity, soon after detection. The sheer number of supernovae discovered by surveys means that not all are characterised spectroscopically. Again, the amateur spectroscopist can play an important role here. (40)

The eruption of Nova Persei 2018 (V392 Per) highlights this broader role. Long before erupting, the object had previously been classified as a dwarf nova, reaching approximately magnitude 14 in outburst. However, its 2018 eruption to magnitude 6.3 revealed it to be a classical nova. BAA VSS observers contributed both photometric and spectroscopic observations during the event. Robin Leadbeater’s spectroscopy provided independent confirmation that it was a nova. These observations formed part of a wider professional study of the nova's evolution. (41)

R Coronae Borealis (RCB) stars provide another particularly strong example of the continuing importance of amateur variable star observations. These rare, hydrogen-deficient, carbon-rich stars normally shine at approximately constant brightness but can undergo sudden and unpredictable declines of several magnitudes. The declines are believed to occur when clouds of carbon-rich dust condense in material ejected from the star and obscure the stellar photosphere. Because the onset of a decline is unpredictable, regular monitoring is essential. The VSS currently includes twelve RCB stars in its observing programme. (13)

When one of these objects begins a sudden decline, an observer familiar with the star may recognise the change immediately. The scientific value is not necessarily extreme photometric precision but rapid identification. Once the decline is detected, other observers can contribute additional photometry, spectroscopy and analysis. A recent example was RY Sagittarii, where John Toone recognised the onset of a decline in August 2022 and alerted the community. (42)

The experienced visual observer therefore remains part of the modern transient-detection system, providing a different kind of sensitivity based on familiarity with the individual star.

## Other variable objects

There are many other variables that can usefully be monitored by amateurs, but a detailed discussion is beyond the scope of this paper. The VSS is regularly invited by professional astronomers to participate on photometric observing campaigns. Two recent examples will suffice.

Tim Cunningham of the Center for Astrophysics at Harvard requested observations of ZZ Psc (also known as G29-38) in support of a James Webb Space Telescope campaign. (43) This is a variable white dwarf of the ZZ Ceti type, which is thought to be surrounded by a debris disc that it is accreting. Tim has prepared a paper on the campaign results which will be submitted to professional journals soon. (44)

Another object that continues to attract significant interest is not actually a variable star at all, but an active galactic nucleus. The blazar OJ 287 is 4 billion light-years away and hosts a supermassive black hole binary. It has produced quasi-periodic optical outbursts over approximately the past 120 years. Mark Kidger is coordinating a VSS campaign on OJ 287. Recently he reported an apparent quasi-periodic signal during the first quarter of 2023, with rapid flares separated by $6.65 \pm 0.34$ days. He interprets the phenomenon as potentially arising from a shock spiralling in the magnetic field of the blazar's relativistic jet. (45)

## Conclusion

Large synoptic surveys have changed variable star astronomy, but they have not removed the need for amateur observations. Instead, they have changed where those observations can make the greatest contribution. The survey era should therefore be viewed as an opportunity rather than a threat to amateur variable star astronomy.

Looking ahead, amateur observers should concentrate on areas where their strengths complement, rather than duplicate, the work of large surveys:

- Visual observers should continue long-term monitoring of bright variables, particularly Mira and semiregular variables, where observations accumulated over decades can reveal changes in period, amplitude and light-curve shape that cannot be identified from a short survey baseline. The continuity of the historical visual record is itself a scientific resource.

- Bright and unpredictable variables remain especially suitable for visual observing. R Coronae Borealis stars, bright novae and other eruptive variables can change unexpectedly, and an experienced observer familiar with an individual star may recognise an unusual event immediately and alert the wider community.
- Visual observers should not regard themselves as obsolete because digital photometry is more precise. Their strengths are speed, simplicity, flexibility and familiarity with individual stars. For some bright variables, the human eye remains a remarkably effective detector. Moreover, many objects are simply too bright for surveys to monitor.
- Digital observers have an important role in time-series photometry, particularly where the detailed shape and timing of a light curve contain more information than isolated brightness measurements. Eclipsing binaries, cataclysmic variables, rapidly pulsating stars and transient events are especially promising targets. Multicolour photometry with a range of filters can be especially useful with some times of variables such as LPVs and symbiotics. Smart telescopes offer great potential.
- Eclipsing binaries offer an excellent long-term programme for digital observers. Precise timings of minima, accumulated over many years, can reveal changes in orbital period caused by mass transfer, magnetic activity or additional bodies. A coordinated network of amateurs can produce a much longer sequence of eclipse timings than most professional observing programmes.
- Cataclysmic and other eruptive variables should remain a major focus. Survey discoveries will provide an ever-growing population of new objects, while amateurs can supply the intensive monitoring needed to determine their behaviour. Dwarf-nova outbursts, superhumps, flickering and the spin periods of magnetic systems are particularly well suited to amateur time-series observations.
- Rapid follow-up of transient and unusual objects will become increasingly important. Novae, dwarf-nova outbursts, R Coronae Borealis declines and other rare events may evolve significantly between successive survey observations. Amateurs can respond within hours and continue observing throughout the event.
- Long-term programmes should remain a priority. Pulsating red giants, semiregular variables, symbiotic stars, RCB stars and other slowly changing objects can benefit enormously from observations extending over decades. The objective should be to maintain an unbroken record rather than simply maximise the number of observations obtained in a single season.
- Amateurs can profitably use surveys as a source of targets. Rather than attempting to reproduce the survey's discovery function, observers can select unusual or scientifically interesting objects from survey alerts and provide the detailed follow-up needed to characterise them.
- Collaboration between amateurs will become increasingly important. Networks of observers at different longitudes can provide continuous coverage of rapidly changing objects, while shared observing programmes can ensure that important targets continue to be monitored when individual observers encounter poor weather or other constraints.

- Collaborations with professional astronomers in which they provide guidance on science objectives, as well has contributing observations with instrumentation or wavelengths not accessible to amateurs (multi-messenger astronomy), remain important
- Where equipment and expertise permit, amateur spectroscopy can provide valuable complementary information on novae, supernovae and other transient phenomena, particularly when rapid observations are required. Professional observatories are limited in their ability monitor variable stars spectroscopically. They may be able to obtain spectra of a few targets and often there will be no opportunity to obtain spectra. Amateur spectroscopy gives the opportunity to obtain spectra where none would otherwise have been acquired, or to provide spectra at a much higher cadence. Similarly, amateurs are beginning to contribute polarimetry of variable stars.

## After word: what motivates the amateur observer

The focus of this paper has been on amateur contributions to the *science* of variable star astronomy. There is, however, another reason why amateur observers continue to observe variable stars, and it is not purely scientific.

The famous variable star observer, Leslie Peltier wrote about the attraction of communing with the variables: ‘A variable star was a completely new experience; it was not just something that was THERE; it was something that was HAPPENING!’. (46)

For others, the attraction lies simply in the pleasure of observing and in the quiet companionship of the night sky. After a day spent dealing with the pressures and distractions of everyday life, there can be something restorative about stepping outside on a cold, clear night and turning a telescope towards a familiar star. Over time, these stars can become almost like old friends. Their changing brightness, their familiar star fields and their occasional surprises become part of the observer's life. The observer goes out night after night not because an observation is required, but because they want to see what “their” stars are doing.

This personal connection with individual stars may be difficult to quantify in scientific terms, but it is an important part of what has sustained amateur variable star astronomy for generations. And, perhaps unexpectedly, it can also be what keeps the long and invaluable scientific record alive, even in the era of synoptic surveys.

### Acknowledgments

This research made use of the BAA VSS Database, the NASA/Smithsonian Astrophysics Data System, the AAVSO Variable Star Index, and the SIMBAD Astronomical Database operated through the Centre de Données Astronomiques (Strasbourg, France). James Dawson and Richard Severn kindly assisted in the production of Figure 3. I thank Dr. Brian Kloppenborg, AAVSO Executive Director, for his fascinating talk, ‘How AAVSO is adapting to the sky survey era’, at the 2025 BAA VSS meeting which stimulated my thinking about the future role of the amateur variable star observer. Finally, I thank the two referees for helpful feedback which has improved the paper.

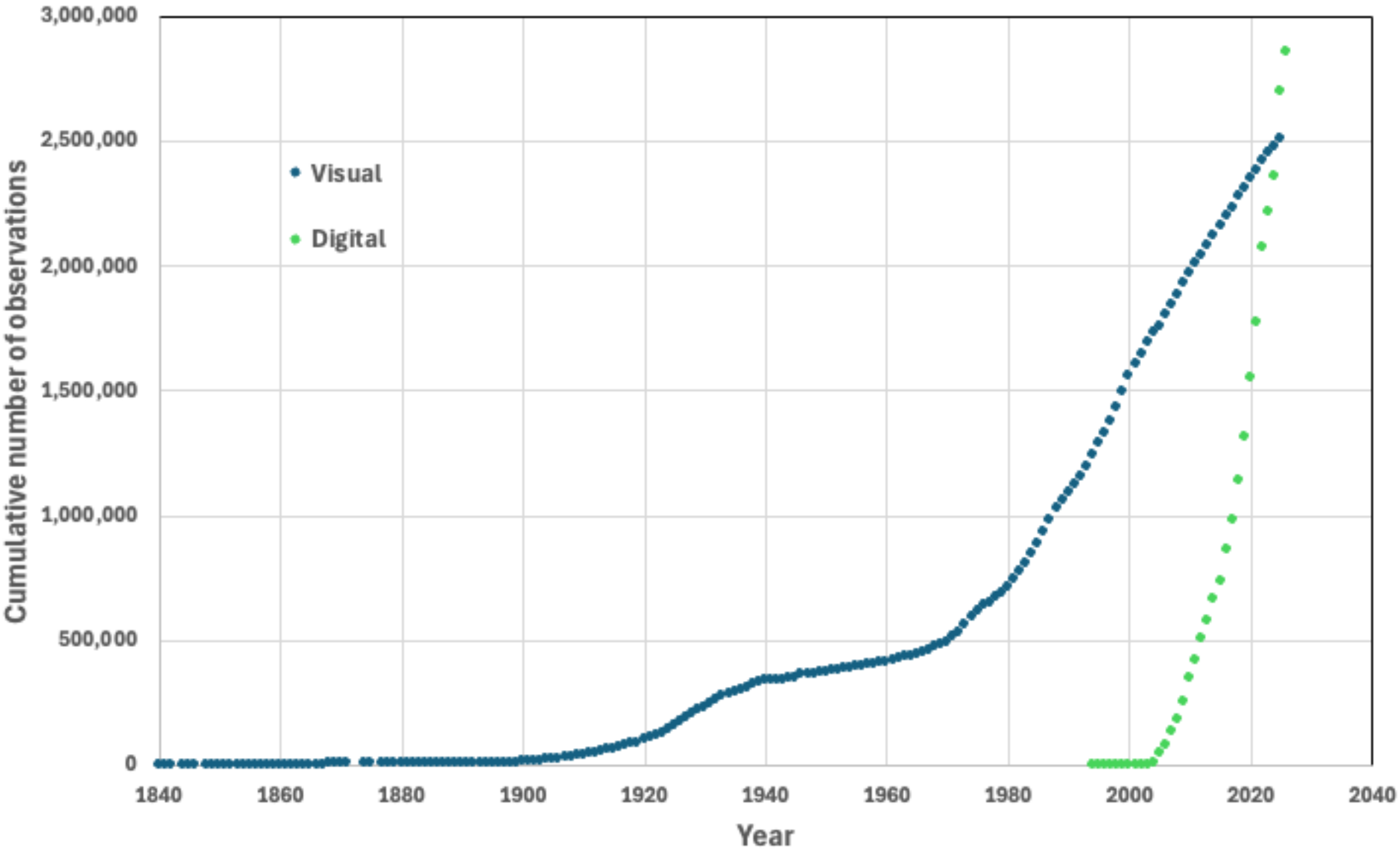

**Figure 1: Cumulative plot of visual and digital observations in the BAA Variable Star Section database from 1840 to 2025**

Digital observations include those made with CCD or CMOS cameras, digital SLRs and smart telescopes. The apparent tail-off in observations for 2026 is because data were extracted part way through the year, on 15 August 2026.

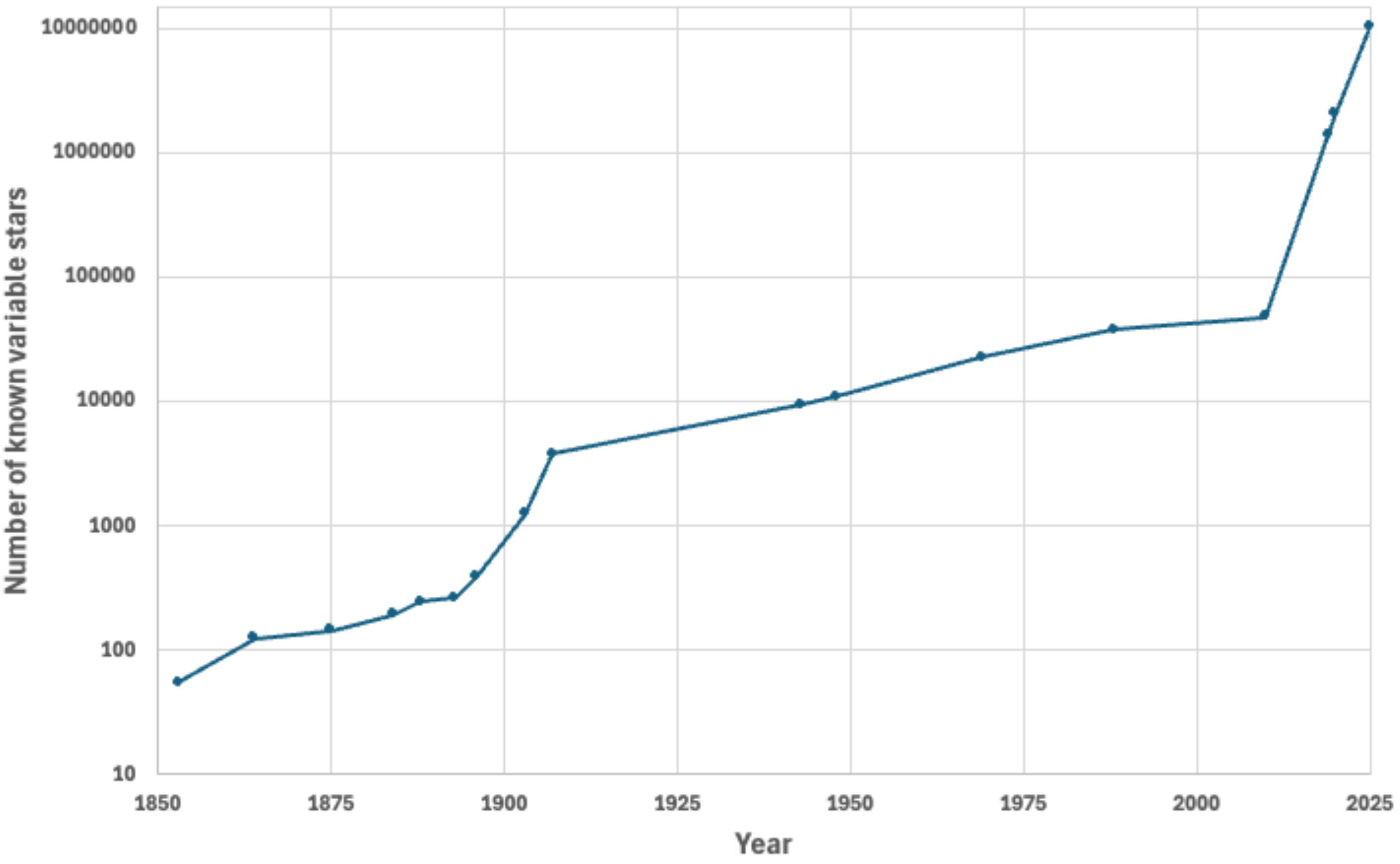

**Figure 2: Number of known variable stars**

Data sources: Norman Robert Pogson catalogue of 53 known variable stars made at the Radcliffe Observatory, Oxford, (47); G.F Chamber’s catalogue of 123 variable stars (48); Schönfeld/Winnecke 1875 list of 143 variables (49); J.E. Gore’s 1884 list of 191 variables (50); J.E. Gore’s revised 1888 list of 243 variables (51); S.C. Chandler’s second catalogue of 260 variables, 1893 (52); S.C. Chandler’s third catalogue of 393 variables, 1896 (53); A. J. Cannon’s Provisional Catalogue of 1227 variable stars, 1903 (54); A. J. Cannon’s Second Catalogue of 3,748 variable stars, 1907 (55); Astronomische Gesellschaft 1943 catalogue of 9,748 variables (56); General Catalogue of variable stars (GCVS) I, 10,930 (1948) (57); GCVS III, 22,649 (1969) (57); GCVS IV 37,470 (1988) (57); 80th Name-List in April GCVS 2013 contained 47,811 variables in 2010 (2013) (58); 2019: 1,391,027 — AAVSO VSX after the major OGLE addition (6); 2020: 2,103,831 — VSX after incorporation of 665,000 ZTF variables (6); 2025: 10.2 million — VSX, reported in November 2025 (6).

Note: some of the historical catalogue counts are inherently not completely homogeneous: the GCVS has stricter designation criteria, whereas VSX incorporates large modern survey catalogues and continually updated classifications.

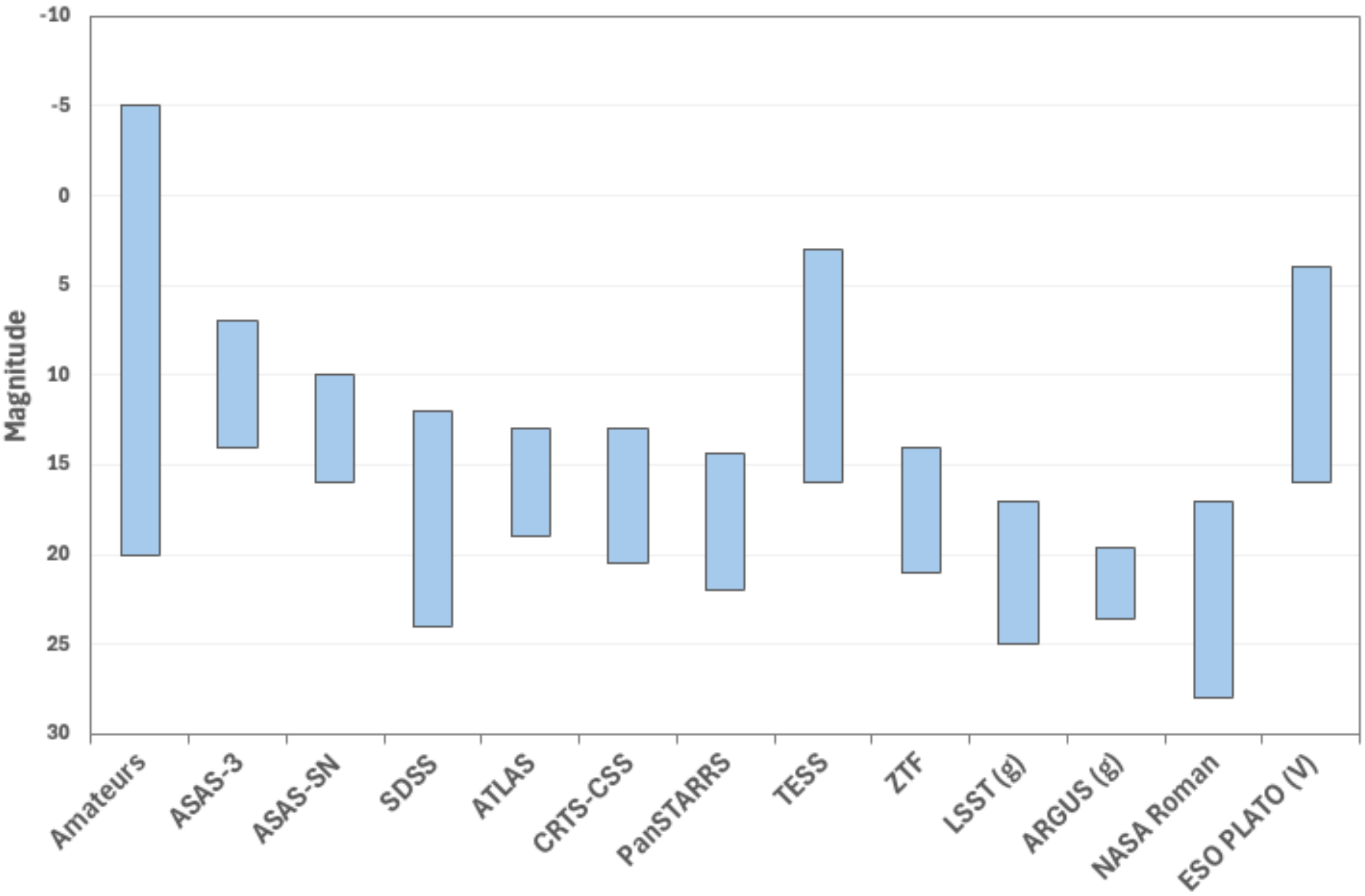

**Figure 3: Approximate magnitude ranges accessible to different observational methods, including visual and digital amateur observations and selected large sky surveys.**

Note that the ranges are illustrative rather than strict instrumental limits.

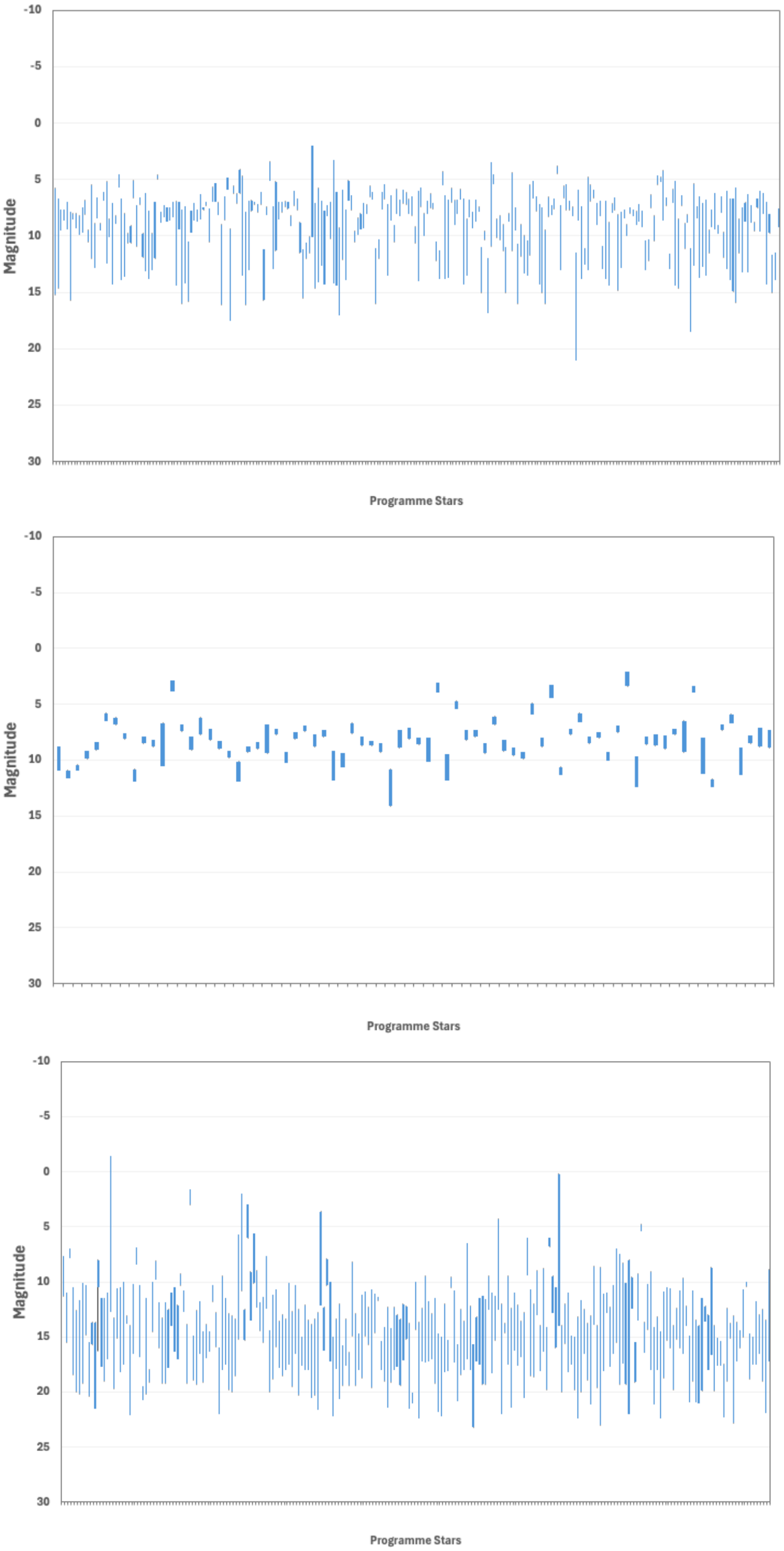

**Figure 4: Magnitude ranges of stars included in the principal BAA Variable Star Section observing programmes. Top: Pulsating stars. Middle: Eclipsing Binaries. Bottom: Cataclysmic Variables and Eruprive stars.** Each tick mark on the x-axis reprsents one programme star. For eclipsing binaris, the primary minimum is dispalyed. In cases where the minimum of any star is unknown, the faintest known limiting magnitude is displayed.

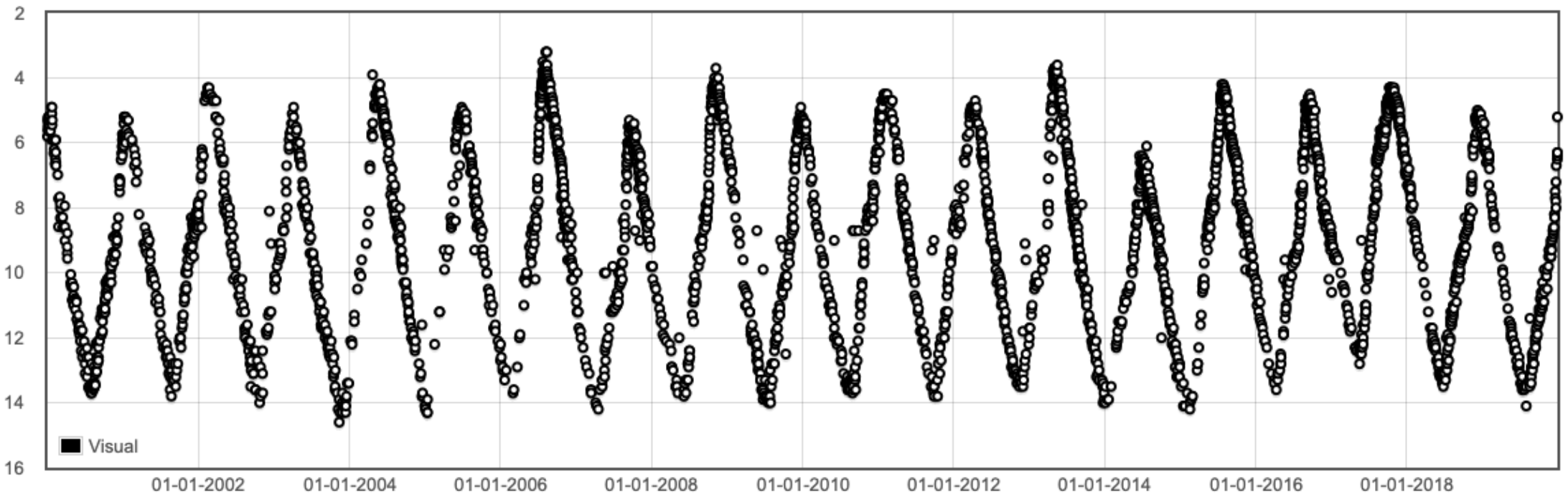

Contributors: P G Abel, S W Albrighton, C M Allen, B J Beesley, P Bishop, N M Bone, R J Bouma, L K Brundle, G A V Coady, H J Davies, R C Dryden, N A Foster, M J Gainsford, B H Granslo, K Griffiths, T L Heywood, V Hull, G M Hurst, A J Johnston, S Johnston, C P Jones, T Jones, M L Joslin, M K Kidger, B MacDonald, B MacDonald, C Mann, T Markham, J Meacham, P Mulligan, R A H Paterson, R Pearce, G Poyner, M Radice, T A Robinson, E W Sawyer, D Scanlan, J D Shanklin, J Shears, G Stefanopoulos, M D Taylor, J Toone, T Vale, N White, A J Wilson

**Figure 5: Twenty years of visual observations of χ Cygni (1 January 2000 to 31 December 2019)**

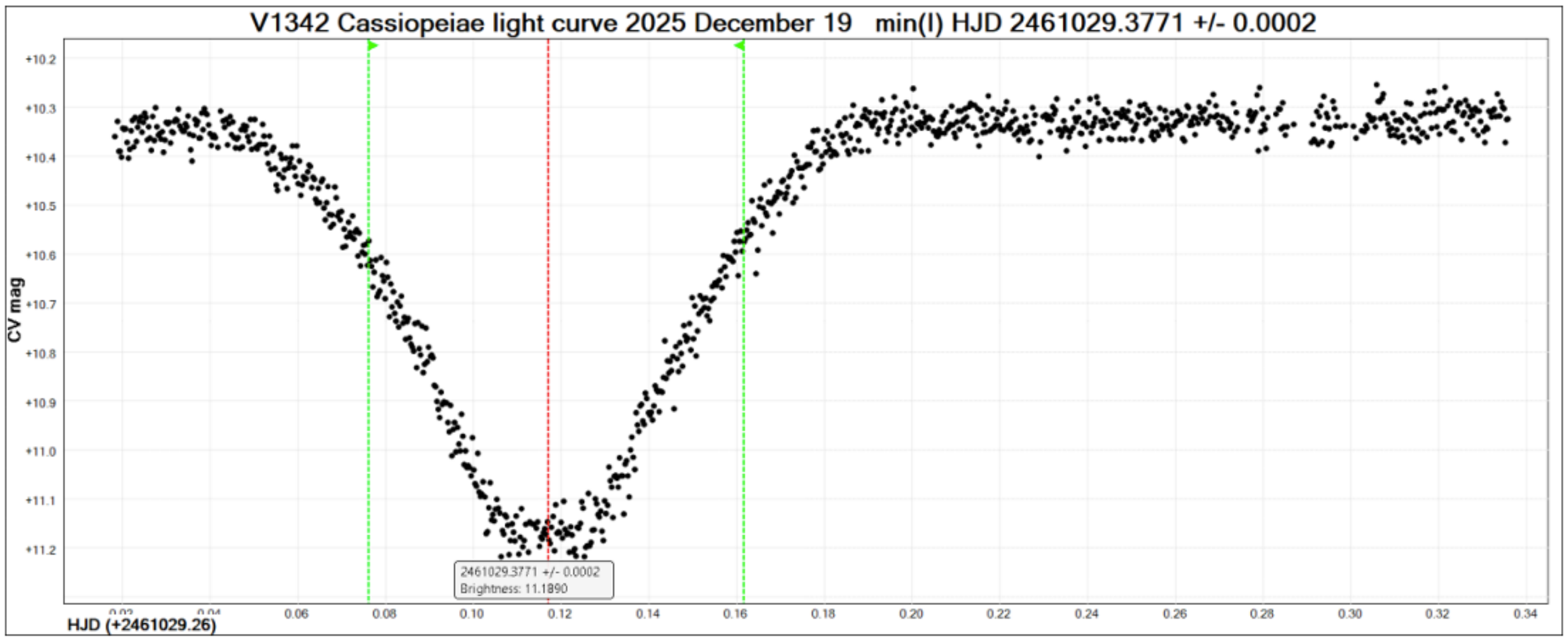

**Figure 6: Primary minimum of the eclipsing binary observed with a smart telescope (David Conner)**

ZWO Seestar S30, 30mm f5. 19 December 2025. From reference (59)

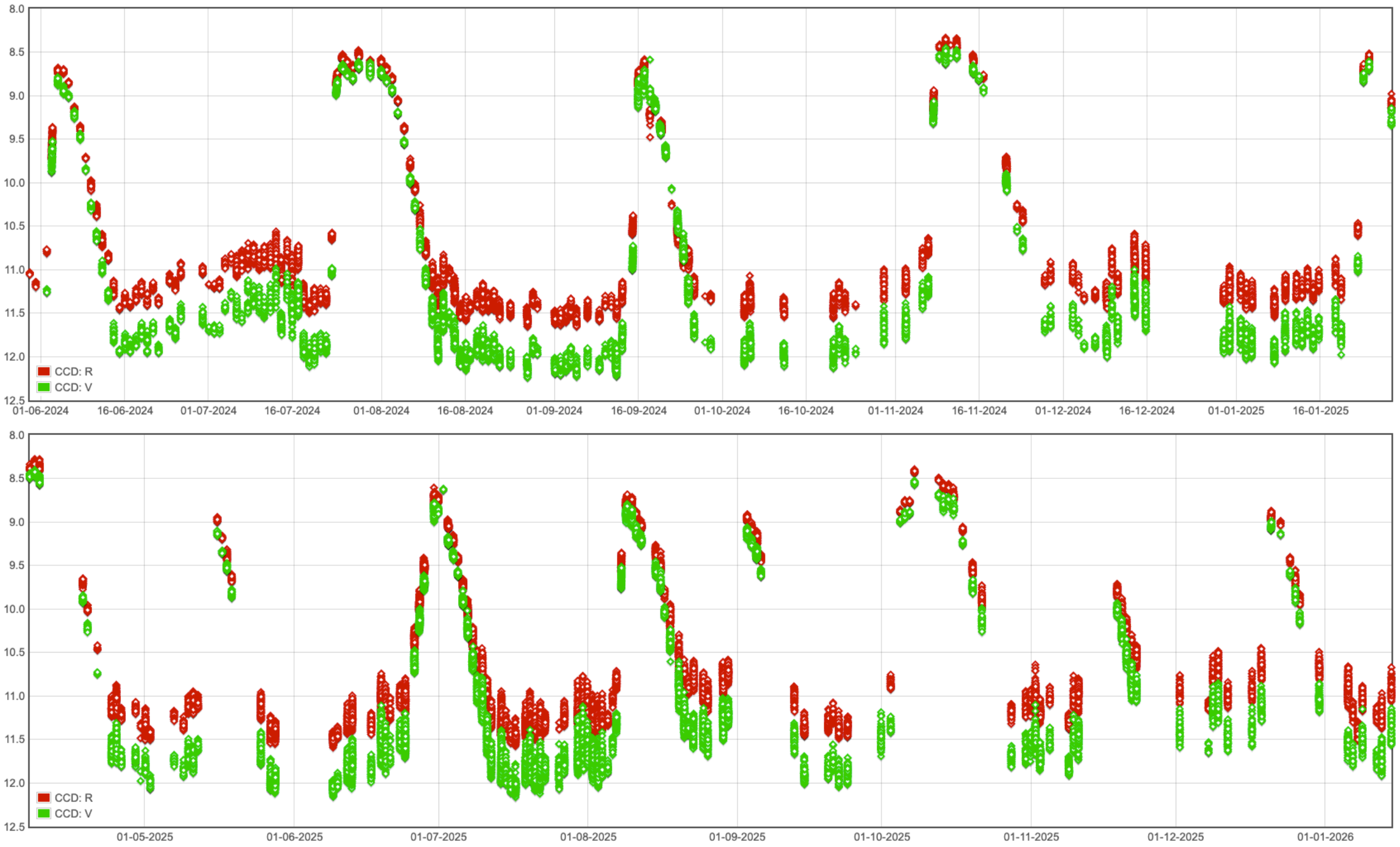

**Figure 7: Light curve of SS Cygni with R and V photometric filters. Top: 1 April 2024 to 31 January 2025. Bottom: 1 April 2025 to 31 January 2026. (Ian Sharp)**

Long photometry runs can give insights into the outburst behaviour of dwarf novae and how it varies. In the case of SS Cyg, Quasi Periodic Oscillations (QPOs) have also been characterised. (31)

| Survey | Location | Photometric range | Photometric filters | Cadence | Sky coverage | Start year | Survey duration |
|---|---|---|---|---|---|---|---|
| **Pan-STARRS** | Haleakalā, Hawaii, USA | ~14 → ~20–22 mag single epoch; stacked ~23.3–21.4 AB depending on filter | g r i z y | Typically ~4 epochs per year, per filter | **~30,000 $deg^2$** ($\delta > -30°$) | 2010 | Not specified |
| **TESS** | **Space observatory,** highly elliptical Earth orbit | ≈ 3 → 16 mag; precision degrades toward faint end | Single broad band, ~600–1000 nm | 20 s / 2 min | 4-camera sector footprint is ~2,300 $deg^2$. Extended mission has **almost full-sky coverage** with multiple visits; but different regions receive very different numbers of visits | 2018 | 2 yr prime; extended mission ongoing |
| **ZTF** | Palomar Observatory, California, USA | ~13 → ~20.5–20.8 AB per 30-s exposure | g r i | Typically ~3 d for public survey | **~15,000–23,000 $deg^2$**, depending on program ($\delta > -30°$) | 2018 | 2018–present |
| **LSST** | Cerro Pachón, Chile | ~16 → 24.0–24.5 AB per visit; 10-yr coadds ~25.6–26.9 | u g r i z y | Typical WFD revisit ~3 d; ~30-s visits | **~18,000 $deg^2$** Wide-Fast-Deep (WFD) footprint | 2026 | 10 yr |
| **ARGUS Optical Array** | Planned ground-based facility; Northern hemisphere | g ≈ 19.6 (1 min) → 23.6 (5-day coadd) | Primarily g + red band | ~1 s high-speed; ~30–60 s baseline; nightly/5-day coadds | **~20,000 $deg^2$**, approximately the visible Northern sky | 2027 planned | ~5 yr planned |
| **NASA Nancy Grace Roman** | **Space observatory,** Sun–Earth L2 | ~17 → ~28 AB per ~57-s exposure; deeper in long integrations | 8 filters with overlapping band passes spanning 480 – 2300 nm | ~5 d for HLTD; ~12 min for Galactic Bulge survey | **~2,000 $deg^2$** High-Latitude Survey; smaller Galactic Bulge fields | 2027 planned | 5 yr prime |
| **ESA PLATO** | **Space observatory,** Sun–Earth L2 | V ≈ 4 → 16 mag [8 - “fast” cameras (V ~ 4 - 8) and 24 “normal” cameras (V~8 - 16)]<br>○ 8 - “fast” cameras (V ~ 4 - 8) | Broad 500–1000 nm; fast cameras 505–700 & 665–1000 nm | 25 s normal; 2.5 s fast cameras | **~2,250 $deg^2$ per long-duration field**; two principal fields planned | 2027 planned | 4 yr nominal |

**Table 1: Characteristics of a range of sky surveys**

The magnitude ranges above should not be interpreted as hard detector limits. Saturation, crowding, sky background, exposure time, filter, source colour and whether single exposures or coadds are being considered can move the effective range by several magnitudes. Also, different survey data sources are sometimes discrepant, especially on photometric range, cadence and sky area covered. These parameters can change during the lifetime of a survey depending on operational or project requires.